\documentclass[twocolumn]{aastex631}
\usepackage{amsmath,amssymb,mathrsfs}
\usepackage{booktabs,array,colortbl}
\usepackage{graphicx}

\shorttitle{Non-Dirichlet GR and the Milky Way}
\shortauthors{Kumar, Enzi, \& Bacon}

\begin{document}
\title{The Milky Way Rotation Curve from
Non-Dirichlet General Relativity}

\author{K. Sravan Kumar}
\affiliation{Institute of Cosmology and Gravitation,
University of Portsmouth,\\
Dennis Sciama Building, Burnaby Road,\\
Portsmouth PO1 3FX, UK}
\email{sravan.kumar@port.ac.uk}

\author{Wolfgang J. R. Enzi}
\affiliation{Institute of Cosmology and Gravitation,
University of Portsmouth,\\
Dennis Sciama Building, Burnaby Road,\\
Portsmouth PO1 3FX, UK}
\affiliation{INAF -- Istituto di Radioastronomia,\\
Via Gobetti 101, I-40129, Bologna, Italy}
\email{wolfgang.enzi@inaf.it}

\author{David J. Bacon}
\affiliation{Institute of Cosmology and Gravitation,
University of Portsmouth,\\
Dennis Sciama Building, Burnaby Road,\\
Portsmouth PO1 3FX, UK}
\email{david.bacon@port.ac.uk}

\begin{abstract}
We investigate the Milky Way galactic rotation curve within a non-Dirichlet formulation of general relativity (ND-GR) based on the Einstein--Hilbert (EH) action for finite timelike hypersurfaces. We retain the canonical momentum associated with the induced hypersurface geometry and use statistical area-to-volume coarse-graining to construct an effective gravitational source. We solve the resulting stationary spherical weak-field equation for the observed baryonic distribution. We confront the predicted circular velocities with 54 measurements from Gaia/APOGEE stellar kinematics and inner-Galaxy H\,{\sc i}/CO observations of the Milky Way (MW) galaxy, accounting for radial correlations through a Gaussian-process covariance. We compare the ND-GR prediction with those from standard (Dirichlet) GR assuming an Einasto dark matter halo with and without stellar-to-halo mass relation (SHMR) priors. We found that ND-GR and the Einasto profile free from SHMR constraints have nearly equal Bayesian evidence. When we impose the SHMR prior, ND-GR is preferred by a logarithmic Bayes factor of approximately $8.2$. Furthermore, finite-radius matching of the ND-GR
solution gives a Keplerian exterior consistent
with recent Gaia-based reconstructions of the
MW rotation curve. The inferred matching radius and effective
Galactic mass are
$17.42^{+0.37}_{-0.32}\,{\rm kpc}$ and
$1.957^{+0.039}_{-0.025}\times10^{11}M_\odot$,
respectively. Thus, our analysis provides a geometrical explanation of the MW galactic rotational curve from non-Dirichlet GR without dark matter or modification of the EH action. In a companion paper, we further test the formalism with the 143 galaxies from the Spitzer Photometry and Accurate Rotation Curves (SPARC) data.

\end{abstract}

\section{Introduction}\label{sec:intro}

The rotation curves of disc galaxies provide a direct probe
of their gravitational dynamics and the distribution of
gravitating matter. Observed circular velocities frequently
exceed those expected from the measured stellar and gaseous
components, revealing the longstanding galactic mass
discrepancy. Within the standard cosmological framework,
this additional gravitational contribution is attributed
to extended dark-matter haloes. The inferred halo
distribution depends on the baryonic mass profile and
the measured radial variation of the circular velocity.
Understanding the physical origin of this gravitational
contribution remains a central problem in galactic
dynamics.

We investigate an alternative description within general
relativity (GR), based on a non-Dirichlet variational
principle for finite timelike hypersurfaces. Starting
from the Einstein--Hilbert action, we allow variations
of the induced hypersurface geometry while imposing
a condition on its extrinsic curvature. The resulting
canonical gravitational momentum contains quasilocal
geometrical information associated with finite regions.
In the statistical description of gravitational
systems, matter and radiation contribute to the
macroscopic gravitational field through their
coarse-grained energy--momentum tensors.
It is natural to extend this statistical treatment
to the canonical geometry of finite timelike
hypersurfaces associated with the evolution of
matter in spacetime. This is particularly relevant
for galaxies, which emerge from the turnaround,
collapse and subsequent evolution of cosmological
overdensities. The statistical geometry of these
hypersurfaces can therefore carry information about
the formation and gravitational evolution of the
galactic system. By coarse-graining their canonical
geometry, we construct an effective geometrical
contribution to the gravitational field equations.
The spherical and cylindrical applications of this
framework to SPARC galaxies are developed in
\citet{KumarEnziBacon2026}, while its cosmological
application to gravitational clustering in the
cosmic microwave background is developed in
\citet{KumarCMB2026}.

The Milky Way offers a particularly interesting
test of this framework because its outer rotation
curve exhibits a pronounced decline rather than
the approximately flat profiles commonly observed
in external disc galaxies. Recent stellar
kinematic studies based on Gaia DR3 have
consistently recovered a declining circular-speed
profile \citep{Wang2023,Jiao2023,Ou2024}.
\citet{Jiao2023} identified a decrease of
approximately $30\,{\rm km\,s^{-1}}$ between
$19.5$ and $26.5\,{\rm kpc}$, consistent with
a Keplerian decline. The reconstruction of
\citet{Ou2024}, combining Gaia DR3 astrometry
with APOGEE DR17 spectroscopy, likewise reveals
a steep outer decline, which is better described
by an Einasto dark matter halo than by a
generalized NFW profile.

More recently, \citet{Jiao2026} revisited the
stellar kinematic analysis of \citet{Ou2024}
with a refined selection of disc tracers,
a revised radial binning, and a self-consistent
estimate of the tracer density gradient entering
the Jeans equation. Their (\citet{Jiao2026} ) reconstructed outer
rotation curve is consistent with
$V_c(R)\propto R^\gamma$, with
$\gamma=-0.50^{+0.10}_{-0.10}$ for
$R\gtrsim16\,{\rm kpc}$ , after accounting for
their estimated systematic uncertainties.
A flat rotation curve is disfavoured at
approximately $5\sigma$ over this interval.
The persistence of the Keplerian decline under
these methodological revisions provides a
particularly interesting observational motivation
for the finite-radius gravitational configuration
investigated in this work.

The inferred Galactic mass depends significantly
on the adopted dynamical tracers and radial
mass profile. Disc rotation curves favour
relatively low mass estimates, whereas distant
halo stars favour a more extended gravitational
mass distribution.\footnote{
\citet{Jiao2023} inferred a total Galactic mass
of $2.06\times10^{11}M_\odot$.
From the same rotation-curve Gaia dataset,
\citet{Ou2024} obtained halo virial masses of
$1.81\times10^{11}M_\odot$ and
$6.94\times10^{11}M_\odot$ using Einasto and
generalized NFW profiles, respectively.
The DESI DR2 analysis inferred
$M(<80\,{\rm kpc})=6.36^{+0.53}_{-0.48}
\times10^{11}M_\odot$, with systematic
uncertainties calibrated using Auriga
$\Lambda$CDM simulations \citep{DESI2026MW}.}
The reconstruction of circular velocities from
stellar kinematics is itself subject to
systematic uncertainties associated with tracer
selection, axisymmetry, and dynamical
equilibrium.\footnote{
Using three Milky Way-like galaxies from the
FIRE-2 simulations, \citet{Ou2025FIRE} found
deviations of $5$--$20\%$ between the
Jeans-reconstructed and underlying rotation
curves. The magnitude and origin of these
deviations vary among the simulated galaxies.
Their quantitative applicability to the Milky
Way depends on the representativeness of the
simulated systems.}
In this work, we focus on the stellar kinematic
data from Gaia DR3 and APOGEE DR17, together
with H\,{\sc i}/CO measurements of the inner
Galaxy, covering Galactocentric radii of
approximately $3$--$27\,{\rm kpc}$.

An important consideration in the statistical
analysis of Galactic rotation curves is the
correlation between circular-speed measurements
at neighbouring radii. Uncertainties in stellar
distances, the adopted tracer density profile,
and the reconstruction of velocity moments
can generate coherent radial uncertainties.
In particular, \citet{OmanRiley2024} demonstrated
that accounting for radial correlations in the
rotation curve of \citet{Ou2024} has significant
implications for the inferred Galactic mass
distribution.

In this Letter, we apply the spherical
non-Dirichlet GR solution to the Milky Way,
combining Gaia/APOGEE stellar kinematics with
the complementary inner-Galaxy H\,{\sc i}/CO
measurements of \citet{SofueKohno2025}.
We compare the resulting gravitational field
with Einasto dark matter haloes, whose
continuously varying density slope provides
a useful description of declining rotation
curves \citep{Ou2024,Jiao2021}.
We perform a Bayesian analysis incorporating
survey-specific radial correlations through
Gaussian-process (GP) covariance matrices
\citep{Posti2022,OmanRiley2024}, and examine
the influence of the stellar-to-halo mass
relation on the Bayesian evidence.
We further test the sensitivity of the
gravitational predictions to the stellar
kinematic reconstruction by comparing them
with the rotation curves of
\citet{Jiao2023,Jiao2026}, without refitting,
and perform a separate fit to the Ou
measurements using their individual velocity
uncertainties.

\section{Non-Dirichlet GR from the action principle}
\label{sec:action}

We consider a statistical family of finite timelike
hypersurfaces $\{\Sigma_\alpha\}$, generated by the time
evolution of closed spatial surfaces. On a representative
finite spacetime region $M$, with timelike hypersurface
$\Sigma$, the Einstein--Hilbert (EH) action with minimally
coupled matter is ($c=1$)
\begin{equation}
 S[g,\psi]=\frac{1}{2\kappa}
 \int_M d^4x\sqrt{-g}\,\mathcal R+S_m[g,\psi],
 \qquad \kappa=8\pi G.
 \label{eq:action}
\end{equation}
The intrinsic metric and extrinsic curvature are
$h_{ab}=g_{\mu\nu}e^\mu{}_ae^\nu{}_b$ and
$K_{ab}=e^\mu{}_ae^\nu{}_b\nabla_\mu n_\nu$,
where $e^\mu{}_a$ are the hypersurface tangents
and $n^\mu$ is the outward spacelike unit normal.
Defining $K=h^{ab}K_{ab}$ and
$\Pi_{ab}=K_{ab}-Kh_{ab}$,
the metric variation gives
\citep{York1972,GibbonsHawking1977,BrownYork1993,Padmanabhan2014}
\begin{align}
 \delta S={}&\frac{1}{2\kappa}\int_M d^4x\sqrt{-g}\,
 (G_{\mu\nu}-\kappa T^{(m)}_{\mu\nu})
 \delta g^{\mu\nu}\nonumber\\
 &-\frac{1}{\kappa}\int_\Sigma d^3y\,
 \delta(\sqrt{|h|}K)\nonumber\\
 &+\frac{1}{2\kappa}\int_\Sigma d^3y\sqrt{|h|}\,
 \Pi_{ab}\delta h^{ab}.
 \label{eq:variation}
\end{align}

The variational principle specifies the admissible metric
variations on $\Sigma$ and in its normal direction.
In the conventional Dirichlet formulation, the
Gibbons--Hawking--York term cancels the second term in
Equation~(\ref{eq:variation}), while fixing the induced
metric eliminates the third. Here we retain the EH action
and impose the non-Dirichlet condition
\begin{equation}
 \delta(\sqrt{|h|}K)=0,
 \qquad \delta h_{ab}\neq0.
 \label{eq:nd}
\end{equation}
In Gaussian normal coordinates $\lambda$, where
$K_{ab}=\frac12\partial_\lambda h_{ab}$,
this condition becomes
\begin{equation}
 \left.(\partial_\lambda\chi+K\chi)\right|_\Sigma=0,
 \qquad \chi\equiv\delta\ln\sqrt{|h|}.
 \label{eq:mw_normal_variation}
\end{equation}
The non-Dirichlet condition thus relates the normal
derivative of the metric variation to the variation
of the induced geometry, retaining the canonical
pairing $\Pi_{ab}\delta h^{ab}$ in the collective
variational description of the finite gravitational
system. Its explicit tensorial form is derived in
Appendix~\ref{app:normal_variations}.

We normalize the canonical geometry relative to an
isometrically matched Minkowski hypersurface, defining
\begin{equation}
 P_{ab}=\Pi_{ab}-\Pi^{\rm ref}_{ab},
 \qquad
 \tau^{\rm ren}_{ab}=-\frac{P_{ab}}{\kappa}.
 \label{eq:mw_reference}
\end{equation}
The reference subtraction removes the extrinsic
curvature contribution associated with the embedding
of the same induced geometry in Minkowski spacetime.
The residual canonical geometry thus characterizes
the gravitational configuration of the finite region.
The reference-subtracted Brown--York tensor
$\tau^{\rm ren}_{ab}$ encodes the quasilocal gravitational
energy and stress associated with the finite region
\citep{BrownYork1993,BrownLauYork2002}.

We combine the canonical geometry of neighbouring
timelike hypersurfaces through a covariant area-to-volume map $\mathscr C_\ell$ acting on their spatial cuts:
\begin{equation}
 T^{(\rm geom)}_{\mu\nu}(X)
 =-\frac{1}{\kappa}
 \mathscr C_\ell[P]_{\mu\nu}(X).
 \label{eq:cg}
\end{equation}
This map projects and transports the surface tensors to
a common evaluation point $X$ and converts their energy
and stress per unit area into effective volume densities.
For an ensemble with an integrable collective metric
variation, the geometrical contribution defines an
effective functional through
\begin{equation}
 \delta\Gamma_{\rm geom}
 =-\frac12\int_M d^4x\sqrt{-g}\,
 T^{(\rm geom)}_{\mu\nu}\delta g^{\mu\nu}.
 \label{eq:mw_effective_variation}
\end{equation}
Combining the collective geometrical variation with
the spacetime contribution in
Eq~(\ref{eq:variation}), stationarity with
respect to independent macroscopic metric variations
yields
\begin{equation}
 G_{\mu\nu}=\kappa\left(
 T^{(m)}_{\mu\nu}+T^{(\rm geom)}_{\mu\nu}
 \right).
 \label{eq:effective}
\end{equation}
The statistical prescription and its variational
integrability and conservation conditions are described
in Appendix~\ref{app:theory} and the companion works
\citep{KumarEnziBacon2026,KumarCMB2026}.

The physical assumptions, motivations and resulting
gravitational dynamics of the Dirichlet and
non-Dirichlet descriptions of the Milky Way are
summarized in Table~\ref{tab:dirichlet_comparison}
in Appendix~\ref{app:theory}.

\subsection{Stationary weak-field geometry}

We consider the stationary, spherically symmetric
weak-field metric
\begin{equation}
 ds^2=-(1+2\Phi)dt^2
 +(1-2\Psi)(dR^2+R^2d\Omega^2),
 \label{eq:mw_weakmetric}
\end{equation}
with $|\Phi|,|\Psi|\ll1$. For a spherical spatial cut,
let $u^a$ be the unit timelike tangent and
$q_{ab}=h_{ab}+u_au_b$ its two-dimensional spatial
metric. The reference-subtracted Brown--York energy
density and tangential stress are
(Appendix~\ref{app:theory})
\begin{align}
 \varepsilon_{\rm BY}
 &=\tau^{\rm ren}_{ab}u^au^b
 =\frac{2\Psi'}{\kappa},\nonumber\\
 p_{\rm BY}
 &=\frac12q^{ab}\tau^{\rm ren}_{ab}
 =\frac{\Phi'-\Psi'}{\kappa}.
 \label{eq:mw_byprojections}
\end{align}
Here primes denote radial derivatives. The corresponding
coarse-grained energy--momentum tensor in the stationary
scalar sector can be decomposed as
\begin{equation}
 T^{(\rm geom)}_{\mu\nu}
 =\rho_{\rm geom}u_\mu u_\nu
 +p_{\rm geom}\gamma_{\mu\nu}
 +\pi^{(\rm geom)}_{\mu\nu},
 \label{eq:mw_stress_decomp}
\end{equation}
where $\gamma_{\mu\nu}=g_{\mu\nu}+u_\mu u_\nu$,
and $\rho_{\rm geom}$, $p_{\rm geom}$ and
$\pi^{(\rm geom)}_{\mu\nu}$ are the effective energy
density, isotropic pressure and trace-free spatial stress,
respectively.

The tangential projector of each spatial cut is
$q_{ij}=\gamma_{ij}-n_i n_j$. For an isotropically
weighted ensemble of transported spherical cuts,
\begin{equation}
 \langle p_{\rm BY}n_i n_j\rangle
 =\frac13\langle p_{\rm BY}\rangle\gamma_{ij}.
 \label{eq:mw_stressaverage}
\end{equation}
Consequently, the averaged tangential stress becomes
$\langle p_{\rm BY}q_{ij}\rangle
=\frac23\langle p_{\rm BY}\rangle\gamma_{ij}$.
In the scalar sector, where tensor transport and
coarse-graining introduce no additional trace-free
stress, we obtain $\pi^{(\rm geom)}_{ij}=0$.
The effective geometrical source therefore takes the form
\begin{equation}
 T^{(\rm geom)\,\mu}{}_\nu
 =\operatorname{diag}
 (-\rho_{\rm geom},p_{\rm geom},
 p_{\rm geom},p_{\rm geom}).
 \label{eq:mw_isotropic_source}
\end{equation}

Neglecting the spatial stresses of non-relativistic
baryonic matter at leading order, the $00$, trace-free
spatial and spatial trace components of the effective
Einstein equations (\ref{eq:effective}) give
\begin{align}
 \nabla^2\Psi
 &=\frac{\kappa}{2}
 (\rho_{\rm bar}+\rho_{\rm geom}),
 \label{eq:mw_perturbed00}\\
 \left(\partial_i\partial_j
 -\frac13\delta_{ij}\nabla^2\right)(\Psi-\Phi)
 &=\kappa\pi^{(\rm geom)}_{ij}=0,
 \label{eq:mw_tracefree}\\
 2\nabla^2(\Phi-\Psi)
 &=3\kappa p_{\rm geom}.
 \label{eq:mw_spatialtrace}
\end{align}
In spherical symmetry, the trace-free equation reduces to
\begin{equation}
 (\Psi-\Phi)''-\frac{(\Psi-\Phi)'}{R}=0,
 \qquad \Psi-\Phi=a+bR^2.
 \label{eq:mw_slip_solution}
\end{equation}
We match the finite galactic region at $R_{\rm out}$
to a weak-field Schwarzschild exterior, for which
$\Phi_{\rm out}=\Psi_{\rm out}$. Smooth matching of the
induced geometry and extrinsic curvature implies
continuity of the gravitational slip and its radial
derivative. Thus,
$(\Psi-\Phi)'|_{R_{\rm out}}=2bR_{\rm out}=0$
fixes $b=0$, while continuity of the potentials
fixes $a=0$. We therefore obtain
\begin{equation}
\Phi=\Psi\equiv\Phi_{\rm tot},
 \qquad p_{\rm geom}=0.
 \label{eq:mw_noslip}
\end{equation}
The vanishing effective pressure follows directly from
the spatial trace equation (\ref{eq:mw_spatialtrace}).
Consistently, the Brown--York tangential stress vanishes,
$p_{\rm BY}=0$, whereas its quasilocal energy density
remains
\begin{equation}
 \varepsilon_{\rm BY}
 =\frac{2}{\kappa}\Phi_{\rm tot}'(R).
 \label{eq:mw_byenergy}
\end{equation}
Thus, the statistical geometry of finite timelike
hypersurfaces contributes an effectively pressureless
gravitational source in the stationary weak-field regime.
We determine its energy density through the radial
area-to-volume averaging in Section~\ref{sec:gr}.

\section{Milky Way data and radial models}\label{sec:models}

We combine 37 circular-speed measurements
from \citet{Ou2024} at
$R=6.27$--$27.31\,{\rm kpc}$ with 17
nonoverlapping inner-Galaxy measurements from
\citet{SofueKohno2025} at
$R=3.06$--$6.06\,{\rm kpc}$.
The stellar rotation curve of \citet{Ou2024}
is reconstructed using the radial Jeans
equation applied to a sample of 33,335 red
giant branch (RGB) stars, with stellar distances
inferred using APOGEE DR17 spectroscopy and
photometric measurements in combination with
Gaia DR3 data.

The radial sampling of this reconstruction
deserves particular attention. Most of its
measurements correspond to radial bins of
width $\Delta R=0.5\,{\rm kpc}$.
As demonstrated by \citet{Jiao2026}, the
median uncertainty in the Galactocentric
radius of the stellar tracers exceeds this
bin width beyond $R\simeq15\,{\rm kpc}$.
Uncertainties in stellar positions can
therefore redistribute tracers between
neighbouring radial bins, while common
assumptions entering the Jeans equation
can generate coherent uncertainties across
several bins. This motivates our statistical
treatment of radial correlations through
a GP covariance.

\citet{Jiao2026} reconstruct the rotation
curve starting from the stellar sample of
\citet{Ou2024}, with additional kinematic
selection criteria yielding 29,285 RGB
stars. They adopt a characteristic radial
bin width of $1\,{\rm kpc}$, require at
least 16 stars per bin in the outer disc,
and estimate the tracer density gradient
from the selected stellar population.
Their final reconstruction comprises 19
measurements over
$R=6.60$--$25.53\,{\rm kpc}$, with quoted
uncertainties incorporating both statistical
and systematic contributions.

We retain the 37-point reconstruction of
\citet{Ou2024} in
our Bayesian analysis, explicitly accounting
for radial correlations, and use the 18-point
and 19-point reconstructions of
\citet{Jiao2023,Jiao2026}, respectively,
as external comparisons.
This provides a test of the sensitivity of
our gravitational predictions to changes in
the stellar tracer selection, radial sampling,
and Jeans reconstruction methodology,
while avoiding double counting of the
overlapping stellar information.

For the baryonic distribution, we use the B2 decomposition adopted by \citet{Ou2024},
comprising the stellar disc, Hernquist bulge, H\,{\sc i}, H$_2$, and dust
\citep{deSalas2019,Ou2024}.
We describe the disc, bulge, and gas
contributions to the squared circular speed with three positive scaling factors,
$f_d$, $f_b$, and $f_g$:

\begin{equation}
V_{\rm bar}^2(R)=f_dV_d^2(R)+f_bV_b^2(R)+f_gV_g^2(R).
\label{eq:baryon}
\end{equation}
The corresponding reference masses are
$M_d=3.65\times10^{10}M_\odot$,
$M_b=1.55\times10^{10}M_\odot$, and
$M_g\simeq1.23\times10^{10}M_\odot$,
where the latter includes the helium correction
used in our mass normalization. The total
baryonic mass is
\begin{equation}
 M_{\rm bar}=f_dM_d+f_bM_b+f_gM_g,
 \label{eq:mbar}
\end{equation}
with a fiducial value of $6.43\times10^{10}M_\odot$.
We assign independent zero-mean Gaussian priors to
$\ln f_j$ with widths $(0.20,0.25,0.30)$, truncated
at $\pm3\sigma_j$. The stellar mass entering the
SHMR is $M_\star=f_dM_d+f_bM_b$.

\subsection{Spherical finite-region solution}
\label{sec:gr}

We now determine the energy density of the pressureless
geometrical source through the statistical area-to-volume
averaging of the Brown--York energy. For nested spherical
timelike hypersurfaces, the spatial cuts have area
$A(R)=4\pi R^2$ at leading weak-field order.
Successive cuts contribute through the geometrical measure
$dA_{\rm nest}(s)=8\pi s\,ds$.
Using Equation~(\ref{eq:mw_byenergy}), we define the
cumulative geometrical scalar $\mathcal E(R)$ through
\begin{align}
 &A(R)\mathcal E(R)
 -A(R_0)\mathcal E(R_0)\nonumber\\
 &\qquad=\frac{\kappa}{2}\int_{R_0}^{R}
 \varepsilon_{\rm BY}(s)\,dA_{\rm nest}(s),\nonumber\\
 &\frac{d}{dR}\left[R^2\mathcal E(R)\right]
 =2R\Phi_{\rm tot}'(R).
 \label{eq:mw_areaaverage}
\end{align}
Here $R_0=R_{\min}$ is the reference radius of the radial
solution. The scalar $\mathcal E$ has dimensions of inverse
length, and the factor $1/2$ follows the normalization
convention for the radial coarse-graining length
$r_{\rm cg}$ \citep{KumarEnziBacon2026}.

The area-to-volume conversion gives the effective
geometrical energy density
\begin{equation}
 \rho_{\rm geom}(R)
 =\frac{\mathcal E(R)}{\kappa r_{\rm cg}},
 \label{eq:mw_density}
\end{equation}
where $r_{\rm cg}^{-1}$ characterizes the effective
surface area per sampled spatial volume in the radial
prescription. Combining this with
Equation~(\ref{eq:mw_noslip}), the coarse-grained
energy--momentum tensor becomes
\begin{equation}
 \boxed{
 T^{(\rm geom)\,\mu}{}_\nu
 =\operatorname{diag}
 \left(-\frac{\mathcal E(R)}{\kappa r_{\rm cg}},
 0,0,0\right).
 }
 \label{eq:mw_pressureless_tensor}
\end{equation}
The statistical geometry of the timelike hypersurfaces
therefore enters the $00$ component of the effective
Einstein equations through
\begin{equation}
 \frac{1}{R^2}\frac{d}{dR}
 \left(R^2\Phi_{\rm tot}'\right)
 =4\pi G\rho_{\rm bar}
 +\frac{\mathcal E(R)}{2r_{\rm cg}}.
 \label{eq:mw_poisson}
\end{equation}

We decompose the total gravitational potential as
$\Phi_{\rm tot}=\Phi_{\rm bar}+\Phi_{\rm geom}$,
with $V_{\rm bar}^2=R\Phi_{\rm bar}'$ and
$4\pi G\rho_{\rm bar}
\equiv R^{-2}(R^2\Phi_{\rm bar}')'$ in the spherical
radial reduction of the baryonic field.
Defining $\mathcal G(R)=R^2\Phi_{\rm geom}'(R)$,
Equations~(\ref{eq:mw_areaaverage}) and
(\ref{eq:mw_poisson}) give
\begin{align}
 \mathcal G'
 &=\frac{R^2\mathcal E}{2r_{\rm cg}},
 \nonumber\\
 \mathcal G''
 &=\frac{R\Phi_{\rm tot}'}{r_{\rm cg}}
 =\frac{V_{\rm bar}^2+\mathcal G/R}{r_{\rm cg}}.
 \label{eq:mw_radialsteps}
\end{align}
Consequently, the statistical geometry of the timelike
hypersurfaces yields the radial gravitational equation
\citep{KumarEnziBacon2026}
\begin{align}
 \boxed{
 \mathcal G''(R)-\frac{\mathcal G(R)}{r_{\rm cg}R}
 =\frac{V_{\rm bar}^2(R)}{r_{\rm cg}}.
 }\nonumber\\
 V_{\text{ND-GR}}^2(R)
 =V_{\rm bar}^2(R)+\frac{\mathcal G(R)}{R}.
 \label{eq:gr}
\end{align}
We solve this equation using modified Bessel functions. Introducing $x=2\sqrt{R/r_{\rm cg}}$, we define the homogeneous modes $h_1=xI_1(x)$ and $h_2=xK_1(x)$; the full solution combines these modes with the baryon-sourced particular integral $\mathcal P(R)$:
\begin{align}
\mathcal G(R)&=\mathcal P(R)+C[h_1(R)+q h_2(R)],\nonumber\\
C&=\frac{\eta GM_{\rm bar}}{h_1(R_{\rm out})+q h_2(R_{\rm out})}\,,
\label{eq:grsol}
\end{align}
where $M_{\rm bar}$ is the total baryonic mass
defined in Eq.~(\ref{eq:mbar}). For the fiducial
B2 model of \citet{Ou2024}, approximately $85\%$
of the total baryonic mass and $99.5\%$ of the
stellar disc mass are enclosed within a sphere
of radius $17.4\,{\rm kpc}$, close to the
inferred matching radius $R_{\rm out}$.
The particular integral is obtained using the radial
Green function, as described in Appendix~\ref{app:radial}.
The scale $r_{\rm cg}$ characterizes the radial
gravitational response of the statistically averaged
timelike hypersurfaces, while $q$ determines the
relative amplitude of the homogeneous modes.

In our companion SPARC analysis
\citep{KumarEnziBacon2026}, the spherical homogeneous
amplitude is normalized through the quadratic
Brown--York energy of an idealized formation region
at turnaround. For the Milky Way, the observed outer
decline motivates a normalization at the present-day
matching radius $R_{\rm out}$. Defining
$h_q(R)=h_1(R)+qh_2(R)$, we obtain from
Eq~(\ref{eq:grsol})
\begin{equation}
 \mathcal G_{\rm hom}(R_{\rm out})
 = C h_q(R_{\rm out})=\eta GM_{\rm bar}.
 \label{eq:mw_eta}
\end{equation}
Thus, $\eta$ measures the effective gravitating mass
associated with the homogeneous geometrical modes
at $R_{\rm out}$ relative to the baryonic mass.
The value $\eta=1$ provides a natural reference
for the amplitude of this contribution. 
For an idealized spherical overdensity in an
Einstein--de Sitter background, the density contrast
at turnaround is $\Delta_{\rm ta}=9\pi^2/16$.
The ratio of the background and interior quadratic
Brown--York energies, evaluated at the same areal
radius, is $\Delta_{\rm ta}^{-2}$.
Matching the homogeneous geometrical modes to the
formation-time configuration gives
$q\simeq-\Delta_{\rm ta}^{-2}
=-(4/3\pi)^4\simeq-0.03245$
\citep{KumarEnziBacon2026}.
The Milky Way, however, has evolved through collapse,
accretion and mergers, including the Gaia--Enceladus
event \citep{Helmi2018}. Such processes can alter
the geometry and matching data of the finite galactic
region. We therefore allow both $q$ and $\eta$ to vary,
adopting a logarithmic prior on $\eta$ over two decades
around unity, $\log_{10}\eta\in[-1,1]$.

We restrict the parameter space to physically
admissible configurations satisfying
\begin{equation}
 h_q(R_{\rm out})>0,\qquad
 V_{\text{ND-GR}}^2(R_i)>0
 \quad \forall i,
 \label{eq:physical_admissibility}
\end{equation}
where $R_i$ are the sampled radial coordinates.
These conditions ensure a positive homogeneous
amplitude normalization and physical circular speeds.

We match the interior solution continuously at $R_{\rm out}$ to the exterior circular-speed profile
\begin{equation}
V_{\text{ND-GR}}^2(R)=\frac{R_{\rm out}}{R}V_{\text{ND-GR}}^2(R_{\rm out}),\qquad R>R_{\rm out}.
\label{eq:match}
\end{equation}
The corresponding exterior rotation curve follows the Keplerian scaling
\begin{equation}
 \boxed{
 V_{\text{ND-GR}}(R)\propto R^{-1/2},
 \qquad
 \frac{d\ln V_{\text{ND-GR}}}{d\ln R}=-\frac12
 }
 \label{eq:kepler}
\end{equation}
The exterior is characterized by the constant effective enclosed mass $M_{\rm eff}=R_{\rm out}V_{\text{ND-GR}}^2(R_{\rm out})/G$. We use this finite-radius matching prescription to examine the Keplerian behaviour inferred from Gaia-based stellar kinematics \citep{Jiao2023}. Within $R_{\rm out}$, the baryonic source and homogeneous modes determine the shape of the gravitational field.

\subsection{Einasto halo and stellar-to-halo mass relation}\label{sec:ein}
For the dark-halo comparison, we adopt the Einasto density profile, whose logarithmic slope steepens continuously with radius:
\begin{equation}
\rho_{\rm Ein}(r)=\rho_{-2}\exp\left[-\frac{2}{\alpha}\left\{\left(\frac{r}{r_{-2}}\right)^\alpha-1\right\}\right],
\label{eq:einasto}
\end{equation}
where $r_{-2}=R_{200}/c_{200}$ and $R_{200}=[3M_{200}/(4\pi\,200\rho_{\rm crit})]^{1/3}$, with $H_0=67.4\,{\rm km\,s^{-1}\,Mpc^{-1}}$. Its enclosed mass is
\begin{equation}
M_{\rm Ein}(<R)=M_{200}\frac{P(3/\alpha,(2/\alpha)(R/r_{-2})^\alpha)}{P(3/\alpha,(2/\alpha)c_{200}^\alpha)},
\label{eq:einmass}
\end{equation}
Here $P(a,x)$ is the regularized lower incomplete gamma function. We calculate the total circular speed from $V_{\rm Ein}^2=V_{\rm bar}^2+GM_{\rm Ein}(<R)/R$. The freedom in the Einasto shape parameter $\alpha$ makes this profile a useful reference for the steep outer decline measured in the Milky Way \citep{Ou2024,Jiao2021}.

We perform two Einasto analyses, distinguished by the prior assigned to $m=\log_{10}(M_{200}/M_\odot)$. In the SHMR analysis we use the $z=0$ relation of \citet{Moster2013},
\begin{equation}
\frac{M_\star^{\rm SHMR}(M_{200})}{M_{200}}=
\frac{2N}{(M_{200}/M_1)^{-\beta}+(M_{200}/M_1)^\gamma},
\label{eq:moster}
\end{equation}
with $\log_{10}(M_1/M_\odot)=11.590$, $N=0.0351$, $\beta=1.376$, and $\gamma=0.608$. We evaluate this relation at the sampled Einasto halo mass $M_{200}$, following the halo-mass convention of the SPARC comparison \citep{KumarEnziBacon2026}. A scatter of $\sigma_\star=0.15$ dex defines the conditional mass prior, which we normalize over $10\le m\le13$:
\begin{align}
\pi_{\rm SHMR}(m\mid M_\star)&=\frac{w(m;M_\star)}{\int_{10}^{13}w(t;M_\star)\,dt},\nonumber\\
w(m;M_\star)&=\exp[-\Delta_\star(m)^2/(2\sigma_\star^2)],\nonumber\\
\Delta_\star(m)&=\log_{10}(M_\star/M_\odot)\nonumber\\
&\quad-\log_{10}[M_\star^{\rm SHMR}(10^m M_\odot)/M_\odot].
\label{eq:shmr}
\end{align}
For the broad-prior comparison, we take $m\sim\mathcal U(10,13)$. Thus the Einasto gravitational profile is common to both analyses, while the halo-population information enters through the mass prior.

\begin{figure*}[t]
\centering
\includegraphics[width=\textwidth]{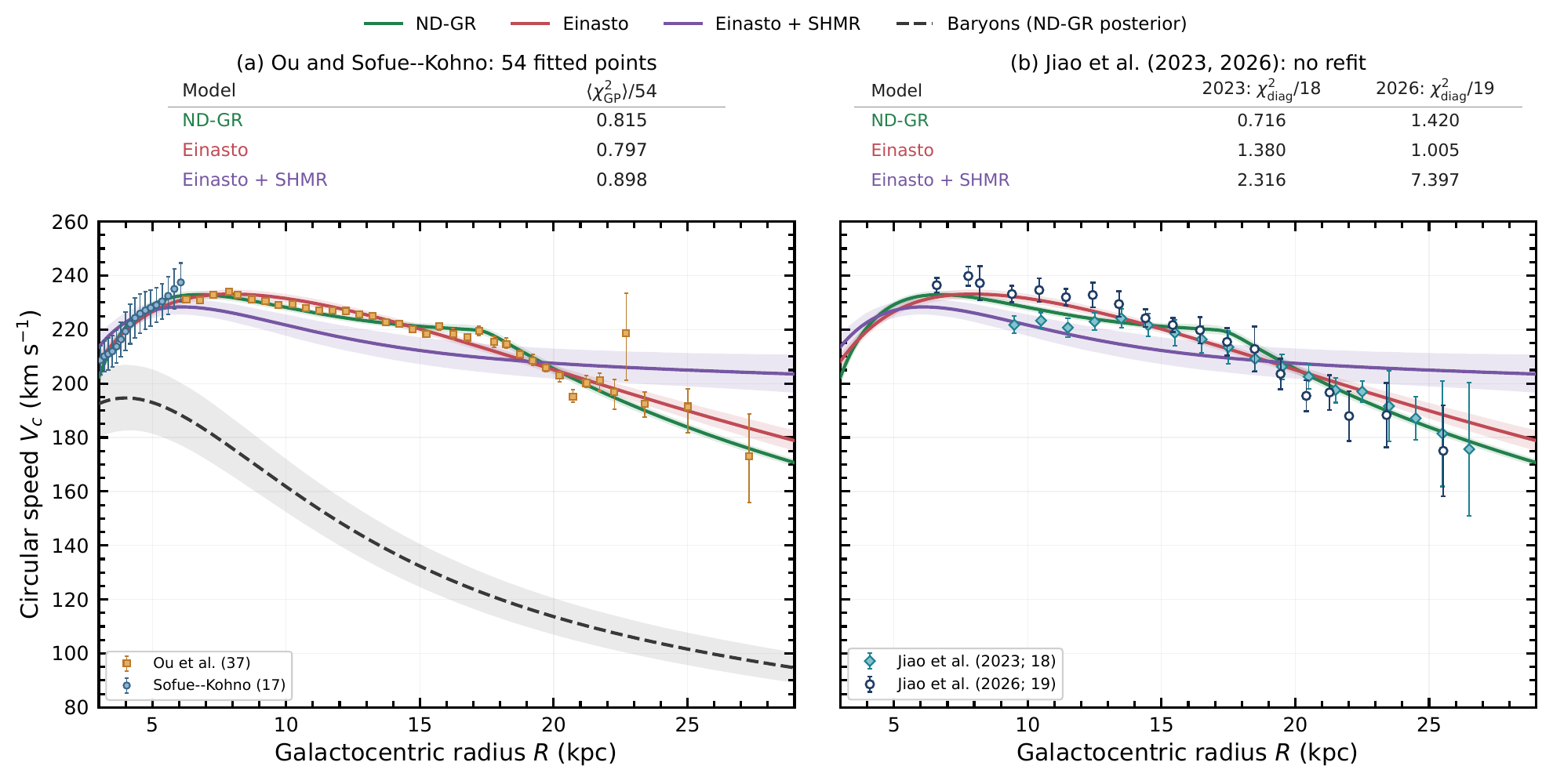}
\caption{Milky Way circular-speed profiles.
Left: the 54 measurements used in the joint
Bayesian analysis, comprising 17 inner-Galaxy
H\,{\sc i}/CO measurements from
\citet{SofueKohno2025} and 37 stellar
measurements from \citet{Ou2024}.
Right: the Gaia-based rotation curves of
\citet{Jiao2023,Jiao2026}, comprising
18 and 19 measurements, respectively,
shown without refitting.
The green, red, and purple curves denote
the posterior-mean spherical ND-GR,
unrestricted Einasto, and SHMR-constrained
Einasto predictions, respectively.
The shaded regions represent the
16th--84th percentiles of the circular-speed
profiles obtained from 4000 posterior draws
per model.
The dashed charcoal curve and its shaded
region show the baryonic contribution
inferred from the ND-GR posterior.
The left table gives the posterior-averaged
GP statistic per measurement,
$\langle\chi^2_{\rm GP}\rangle/54$.
The right table gives $\chi^2_{\rm diag}/N$
for the posterior-mean predictions evaluated
against the published Jiao measurements
and their individual uncertainties.}
\label{fig:curves}
\end{figure*}

\section{Bayesian inference and results}\label{sec:results}

We construct a common likelihood for the
three gravitational models, allowing for
both individual measurement uncertainties
and spatially correlated uncertainties in
the reconstructed rotation curves.
The latter are particularly relevant to the
stellar measurements of \citet{Ou2024},
given their radial sampling relative to
the uncertainties in stellar distances
\citep{Jiao2026}.

The analysis of \citet{OmanRiley2024}
suggests correlations in the Ou rotation
curve extending over radial scales of
approximately $1.5$--$2.5\,{\rm kpc}$,
with velocity amplitudes below
$10\,{\rm km\,s^{-1}}$.
Following \citet{Posti2022,OmanRiley2024},
we model the correlated contribution to
the observational residuals using a
zero-mean Gaussian process with a
squared-exponential radial covariance.
For each survey $s$, the resulting
covariance matrix is

\begin{equation}
K_{ij}^{(s)}=\sigma_i^2\delta_{ij}+A_s^2\exp[-(R_i-R_j)^2/(2\ell_s^2)],
\label{eq:gp}
\end{equation}
Here $\sigma_i$ denotes the individual
measurement uncertainty, $A_s$ determines
the amplitude of the correlated contribution,
and $\ell_s$ characterizes its radial
coherence length.
The GP covariance provides an effective
statistical description of coherent
uncertainties in the reconstructed
circular-speed profiles.
We infer its amplitude and correlation
length separately for the stellar and
gas measurements, reflecting their
different observational and reconstruction
methodologies.
We adopt a block-diagonal covariance
$K={\rm diag}(K^{({\rm Ou})},
K^{({\rm Sofue})})$ and evaluate the
normalized Gaussian likelihood
\begin{equation}
\ln\mathcal L=-\frac12\left(\boldsymbol\Delta^{\!\mathsf T}K^{-1}\boldsymbol\Delta+\ln\det K+54\ln(2\pi)\right),
\label{eq:likelihood}
\end{equation}
Here $\boldsymbol\Delta=\mathbf V_{\rm obs}
-\mathbf V_{\rm model}$.
We infer the gravitational, baryonic and covariance
parameters jointly. We compute the Bayesian evidences
using JAXNS \citep{Albert2020} with 3000 live points.
The adopted prior distributions, physical admissibility
conditions and covariance diagnostics are described in
Appendix~\ref{app:stat}.

We quantify model preference through the Bayesian
evidence,
$Z_{\mathcal M}=\int\mathcal L\pi_{\mathcal M}
\,d\boldsymbol\theta$.
Table~\ref{tab:results} presents the Bayesian evidences
and corresponding Bayes factors.

The spherical ND-GR solution and the unrestricted
Einasto halo receive comparable Bayesian support,
with $\ln B_{\rm GR,Ein}=-0.239$.
Introducing the stellar-to-halo mass relation lowers
the Einasto log evidence by $8.2$, yielding
\begin{equation}
 \boxed{
 B_{\rm GR,Ein+SHMR}\simeq3.67\times10^3.
 }
 \label{eq:shmr_bf}
\end{equation}

The distinction between the two Einasto analyses is
physically significant. While the unrestricted halo
can accommodate the observed radial gravitational
field, the SHMR prior constrains its mass through
the observed stellar distribution and cosmological
halo-population statistics. In ND-GR, the baryonic
distribution directly sources the geometrical
radial equation (\ref{eq:gr}), with no independent
dark matter halo mass.

\begin{deluxetable*}{lrrr}
\tablecaption{Bayesian evidences and Bayes factors
for the joint analysis of 54 Milky Way
circular-speed measurements.
\label{tab:results}}
\tablewidth{0pt}
\tablehead{
\colhead{Model} &
\colhead{$\ln Z$} &
\colhead{$\ln B_{\rm GR,X}$} &
\colhead{$B_{\rm GR,X}$}
}
\startdata
Spherical ND-GR &
$-138.985\pm0.079$ & $0$ & $1$ \\
Einasto (broad mass prior) &
$-138.746\pm0.076$ & $-0.239$ & $0.787$ \\
Einasto + SHMR &
$-147.194\pm0.070$ & $8.208$ & $3.67\times10^3$ \\
\enddata
\tablecomments{
The quoted uncertainties on $\ln Z$ are
internal nested-sampling estimates.
The Bayes factors are defined as
$B_{\rm GR,X}=Z_{\rm GR}/Z_{\rm X}$.
}
\end{deluxetable*}

Figure~\ref{fig:curves} compares the
posterior-mean circular-speed predictions
of the three gravitational models.
For the joint 54-point analysis, we obtain
posterior-averaged GP statistics per
measurement of
$\langle\chi^2_{\rm GP}\rangle/54
=0.815$, $0.797$, and $0.898$
for ND-GR, unrestricted Einasto, and
SHMR-constrained Einasto, respectively.
The covariance accounts for coherent
radial deviations, while the determinant
term $\ln\det K$ provides the corresponding
normalization in the likelihood.

The right panel of Figure~\ref{fig:curves}
tests the resulting gravitational predictions
against the alternative stellar kinematic
reconstructions of \citet{Jiao2023,Jiao2026}.
We quantify their agreement using
\begin{equation}
\frac{\chi^2_{\rm diag}}{N}
=\frac{1}{N}\sum_{i=1}^{N}
\frac{[V_{{\rm obs},i}
-\langle V_{\rm model}(R_i)\rangle]^2}
{\sigma_i^2},
\label{eq:external_chi2}
\end{equation}
where the average is taken over the
posterior obtained from the joint
Ou and Sofue--Kohno analysis.
The individual uncertainties are adopted
from the published Jiao reconstructions.

For ND-GR, we obtain
$\chi^2_{\rm diag}/N=0.716$ and $1.420$
for the 2023 and 2026 reconstructions,
respectively, compared with $1.380$ and
$1.005$ for unrestricted Einasto, and
$2.316$ and $7.397$ for SHMR-constrained
Einasto. Both ND-GR and unrestricted Einasto
describe the alternative stellar kinematic
reconstructions substantially better than
SHMR-constrained Einasto according to this
residual statistic.
In particular, its agreement with the
revised reconstruction of \citet{Jiao2026}
indicates that the inferred gravitational
configuration remains compatible with
the outer decline despite changes in the
stellar kinematic reconstruction.

The inferred geometrical parameters are
$r_{\rm cg}=47.95^{+55.10}_{-24.09}\,{\rm kpc}$,
$\eta=1.71^{+0.51}_{-0.75}$, and
$q=-0.133^{+0.083}_{-0.282}$.
In particular, the matching radius is well constrained,
$R_{\rm out}=17.42^{+0.37}_{-0.32}\,{\rm kpc}$,
despite the broader posterior distributions of the
remaining geometrical parameters.
The inferred Einasto halo mass increases from
$M_{200}=1.60^{+0.23}_{-0.17}\times10^{11}M_\odot$
to $1.09^{+1.11}_{-0.44}\times10^{12}M_\odot$
upon imposing the SHMR prior.
The quoted intervals correspond to the 16th--84th
posterior percentiles.

The posterior median of the effective gravitating
mass $M_{\rm eff}=R_{\rm out}V_{\text{ND-GR}}^2(R_{\rm out})/G$
and its $68\%$ credible interval are
\begin{equation}
 \boxed{
 M_{\rm eff}=1.957^{+0.039}_{-0.025}
 \times10^{11}M_\odot.
 }
 \label{eq:effective_mass}
\end{equation}
Despite the relatively broad posterior on $r_{\rm cg}$,
both the matching radius and the effective gravitating
mass are tightly constrained. The inferred matching
radius is consistent with the radial range over which
\citet{Jiao2026} identify a Keplerian decline,
$R\gtrsim16\,{\rm kpc}$. Interestingly,
\citet{HonmaSofue1996} inferred a Galactic extent
of approximately $15\,{\rm kpc}$ and a total mass
of $(2.0\pm0.3)\times10^{11}M_\odot$ from the pre-Gaia rotation curve.
As shown in Table~\ref{tab:mass_comparison},
our effective gravitating mass agrees with the
rotation-curve-based dynamical mass estimates of
\citet{HonmaSofue1996,Jiao2023,Jiao2026},
as well as the enclosed dynamical mass inferred
from DESI DR2 halo-star kinematics at
$20\,{\rm kpc}$ \citep{DESI2026MW}.
The discrepancy with DESI emerges at larger radii,
where their inferred enclosed mass continues
to increase.

\begin{deluxetable}{lc}
\tablecaption{Comparison of Galactic dynamical mass
estimates from stellar rotation curves and halo-star
kinematics.
\label{tab:mass_comparison}}
\tablewidth{0pt}
\tablehead{
\colhead{Analysis} &
\colhead{Mass ($10^{11}M_\odot$)}
}
\startdata
\citet{HonmaSofue1996} & $2.00\pm0.30$ \\
\citet{Jiao2023} & $2.06^{+0.24}_{-0.13}$ \\
\citet{Jiao2026} & $2.01^{+0.10}_{-0.08}$ \\
\citet{DESI2026MW} ($<20$ kpc) & $1.94^{+0.12}_{-0.12}$ \\
\citet{DESI2026MW} ($<80$ kpc) & $6.36^{+0.53}_{-0.48}$ \\
ND-GR (this work) & $1.957^{+0.039}_{-0.025}$ \\
\enddata
\tablecomments{
The ND-GR mass corresponds to the effective gravitating
mass of the matched Schwarzschild exterior.
The estimates of Honma \& Sofue and Jiao et al.\
are inferred from Galactic rotation curves, whereas
the DESI estimates correspond to enclosed dynamical
masses inferred from halo-star kinematics.
}
\end{deluxetable}

\subsection{Inner-Galaxy dynamics and direct comparison with Ou et al.}
\label{sec:ouonly}

\begin{figure*}[t]
\centering
\includegraphics[width=\textwidth]{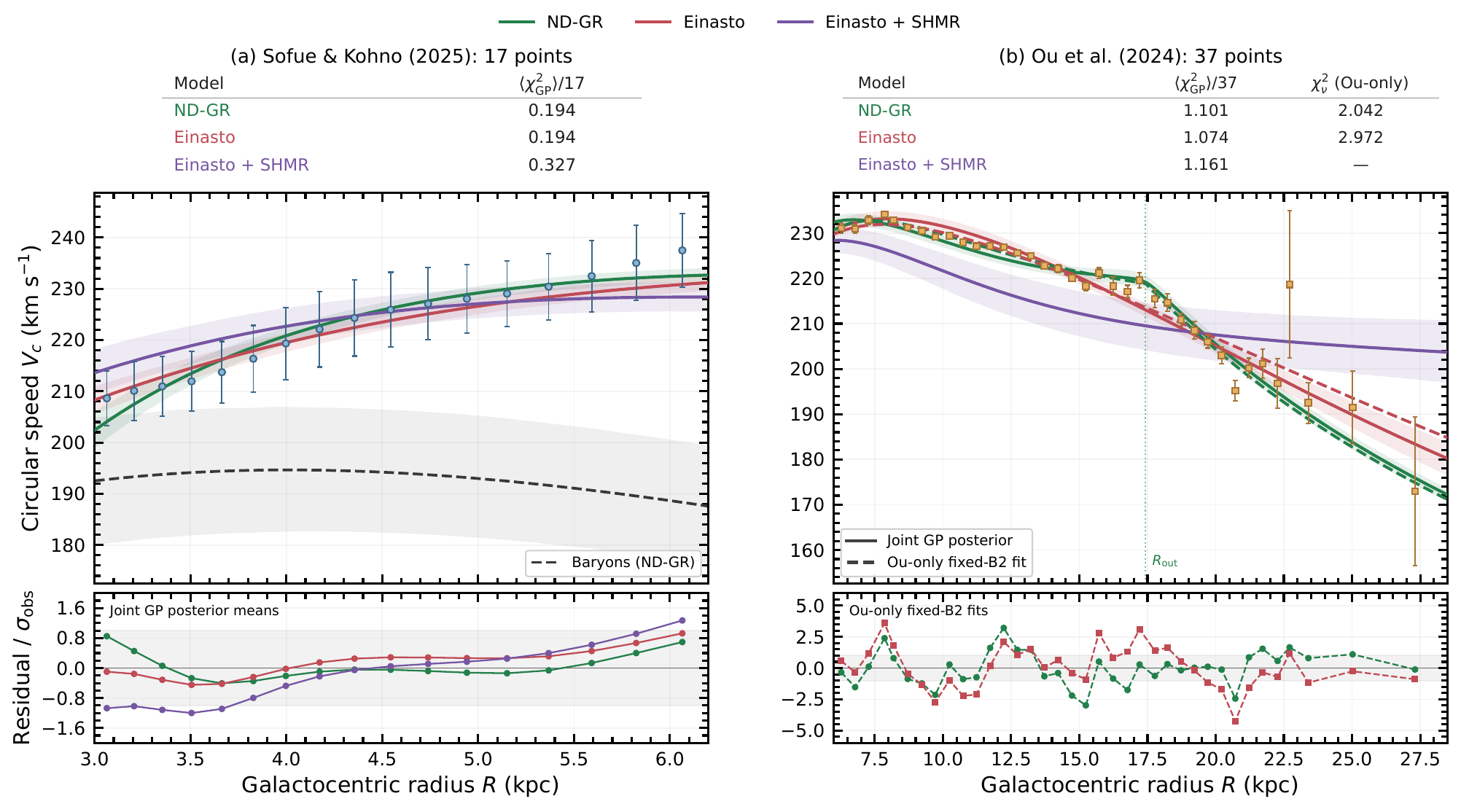}
\caption{Separate comparisons of the
inner and outer Galactic circular-speed
measurements.
Left: the 17 inner-Galaxy H\,{\sc i}/CO
measurements of \citet{SofueKohno2025}.
Right: the 37 stellar measurements
of \citet{Ou2024}.
The solid curves and shaded regions show
the posterior-mean predictions and
16th--84th percentile bands from the
joint GP analysis.
The dashed charcoal curve in the left
panel represents the baryonic contribution
inferred from the ND-GR posterior.
The dashed green and red curves in the
right panel show the separate Ou-only
ND-GR and Einasto fits, respectively,
with the B2 baryonic model held fixed.
The vertical dotted line indicates the
matching radius $R_{\rm out}=17.43\,{\rm kpc}$
of the four-parameter Ou-only ND-GR fit.
The lower panels show residuals normalized
by the individual observational uncertainties,
evaluated for the joint posterior-mean
predictions (left) and the separate
Ou-only fits (right).
The tables report the posterior-averaged
GP statistics per measurement for each
survey and the reduced $\chi^2$ values
for the Ou-only fits.}
\label{fig:ouonly}
\end{figure*}

Figure~\ref{fig:ouonly} separates the contributions
of the inner-Galaxy and stellar measurements to
the joint Bayesian analysis.
For the 17 Sofue--Kohno measurements, we obtain
$\langle\chi^2_{\rm GP}\rangle/17
=0.194$, $0.194$, and $0.327$
for ND-GR, unrestricted Einasto, and
SHMR-constrained Einasto, respectively.
The corresponding values for the 37 Ou
measurements are $1.101$, $1.074$, and $1.161$.
The spherical ND-GR solution thus describes both
the rising inner rotation curve and the declining
outer profile within the same gravitational
configuration.

To compare our radial prediction with the Einasto fit published by \citet{Ou2024} on the same statistical footing, we fit their 37 circular-speed measurements separately. We hold all six B2 baryonic components at the Table~2 reference normalizations and use the individual velocity errors, symmetrized from the quoted upper and lower $1\sigma$ values. We minimize $\chi^2=\sum_{i=1}^{37}[(V_{i,\rm obs}-V_{i,\rm model})/\sigma_i]^2$ and calculate the reduced statistic with $\nu=37-k$ degrees of freedom for $k$ fitted parameters. For this comparison, we use the full Einasto shape range $\alpha\in[0,2]$ employed by \citet{Ou2024}.

The four-parameter ND-GR fit gives
$\chi^2_\nu=2.042$, compared with
$\chi^2_\nu=2.972$ for the three-parameter
Einasto model. Fixing the relative amplitude
of the homogeneous modes to the spherical
turnaround value $q=-(4/3\pi)^4$
\citep{KumarEnziBacon2026}, the three-parameter
ND-GR model gives $\chi^2_\nu=2.042$,
with the same number of free parameters as
Einasto. Our Einasto calculation reproduces
the goodness of fit reported by \citet{Ou2024}.
Figure~\ref{fig:ouonly} displays the corresponding
rotation curves and normalized residuals.

\section{Discussion and conclusions}\label{sec:discussion}

The Gaia-era Milky Way rotation curve provides a
distinctive test of the gravitational field of a
finite galactic system. The cosmological origin
of galaxies, through the turnaround, collapse
and subsequent evolution of overdensities, provides
the physical motivation for treating their canonical
hypersurface geometry statistically, alongside the
coarse-grained distribution of matter.
In our stationary spherical non-Dirichlet GR
formulation, the baryonic distribution sources
a geometrical contribution to the gravitational
field, arising from the statistical geometry of
finite timelike hypersurfaces. The homogeneous
modes of the radial solution characterize the
geometry associated with the formation and
subsequent evolution of the Galaxy, while
finite-radius matching gives a Keplerian exterior.

The resulting ND-GR prediction is consistent with the
pronounced outer decline reported by
\citet{Jiao2023,Ou2024,Jiao2026}.
This behaviour is particularly interesting in view of
the recent statistical analysis of SPARC galaxies by
\citet{BariegoQuintana2026}, which found no systematic
evidence for a Keplerian decline in the baryon-subtracted
rotation curves within their observed radial extent.
The Milky Way therefore provides a distinctive
opportunity to investigate finite-radius gravitational
matching.
The recent reconstruction of \citet{Jiao2026} further
demonstrates that the Keplerian slope persists after
revisions to the stellar tracer selection, radial binning,
and tracer density gradient entering the Jeans equation.
Our ND-GR prediction, obtained from the combined Ou and
Sofue--Kohno measurements, describes both Jiao
reconstructions without further parameter fitting.
The agreement across these different observational
reconstructions supports the finite-radius gravitational
configuration of the Milky Way inferred in our analysis.

The Bayesian analysis, incorporating survey-specific
radial correlations, yields comparable evidence for
ND-GR and Einasto with a broad halo-mass prior.
Including the Moster stellar-to-halo mass relation
as a normalized conditional halo-mass prior favours
ND-GR by a logarithmic Bayes factor of approximately $8.208$.
In the separate Ou-only comparison, with fixed baryonic
normalizations and individual velocity uncertainties,
the four-parameter spherical ND-GR solution gives
a reduced $\chi^2_\nu=2.042$, compared with
$\chi^2_\nu=2.972$ for the three-parameter Einasto
model. Fixing the relative amplitude of the homogeneous
modes to the spherical turnaround value
$q=-(4/3\pi)^4$ gives $\chi^2_\nu=2.042$,
with the same number of free parameters as Einasto.
These complementary statistical tests demonstrate
that the statistical geometry of finite timelike
hypersurfaces provides a competitive description
of the Milky Way rotation curve without introducing a dark matter halo. Furthermore, the effective gravitating mass
of the matched ND-GR exterior,
$M_{\rm eff}\simeq1.96\times10^{11}M_\odot$,
is consistent with the low Galactic dynamical
masses inferred by \citet{Jiao2023,Jiao2026}.
In our framework, this mass arises from the
combined gravitational contributions of the
baryonic distribution and the statistical
geometry of finite timelike hypersurfaces.

The unrestricted Einasto analysis favours a
relatively low halo mass and a large shape
parameter $\alpha$, consistent with the steep
outer decline of the Galactic rotation curve.
Imposing the SHMR shifts the posterior towards
larger halo masses and smaller values of $\alpha$,
resulting in a substantially flatter outer rotation curve. The reduction in Bayesian evidence reflects
the tension between the Galactic rotation curve
and the adopted cosmological stellar-to-halo
mass relation. Further observational constraints
on the GP amplitudes and radial correlation lengths would help quantify the influence of correlated uncertainties on the Bayesian comparison.

The finite-radius matching in ND-GR provides a
definite exterior gravitational field in the isolated
spherical approximation. Interestingly, the enclosed
dynamical mass inferred from DESI DR2 halo-star
kinematics at $20\,{\rm kpc}$,
$M(<20\,{\rm kpc})=1.94^{+0.12}_{-0.12}
\times10^{11}M_\odot$ \citep{DESI2026MW},
is in excellent agreement with our effective
gravitating mass. The discrepancy arises in the
radial evolution of the inferred gravitational field at larger distances, motivating an extension of our analysis to the kinematics of halo stars, stellar streams and satellite galaxies. Environmental tidal contributions can also be incorporated
within the non-Dirichlet GR framework
\citep{KumarEnziBacon2026}, potentially leading to
departures from the Keplerian behavior obtained in
the isolated spherical approximation.
Furthermore, a fully height-dependent cylindrical
treatment of the Milky Way would provide predictions
for the vertical gravitational force near the Sun,
supplying an additional dynamical test of the formalism.

Together with our analysis of 143 SPARC galaxies
\citep{KumarEnziBacon2026} and the cosmological
statistical construction \citep{KumarCMB2026},
the present study advances a unified geometrical
description of gravitational phenomena conventionally
attributed to dark matter, based on the statistical
geometry of finite timelike hypersurfaces within
general relativity.

\section*{Acknowledgements}
WJRE acknowledges the support by the Italian Ministry of University and Research (grant FIS2023-01611, CUP C53C25000300001). 
For the purpose of open access, the authors have applied a Creative Commons Attribution (CC BY) license to any Author Accepted Manuscript version arising.
We thank E. Gaztanaga, H. Desmond, O. Umeh for useful discussions and comments on the earlier versions of the manuscript. 

\clearpage

\appendix
\section{Normal variations and statistical hypersurface geometry}
\label{app:theory}

\begin{table*}[p]
\centering
\small
\setlength{\tabcolsep}{7pt}
\renewcommand{\arraystretch}{1.28}
\begin{tabular}{lll}
\toprule
\rowcolor[gray]{0.88}[\tabcolsep][\tabcolsep]
\parbox[t]{0.21\textwidth}{\raggedright \textbf{Physical aspect}} & \parbox[t]{0.34\textwidth}{\raggedright \textbf{Dirichlet GR + dark matter}} & \parbox[t]{0.34\textwidth}{\raggedright \textbf{Non-Dirichlet GR (this work)}} \\
\midrule
\rowcolor[gray]{1}[\tabcolsep][\tabcolsep]
\multicolumn{3}{l}{\normalfont\itshape I. Fundamental assumptions} \\
\rowcolor[gray]{0.94}[\tabcolsep][\tabcolsep]
\parbox[t]{0.21\textwidth}{\raggedright\textbf{Gravitational action}} & \multicolumn{2}{c}{Einstein--Hilbert action ($S_{\rm EH}$)}\\
\rowcolor[gray]{1}[\tabcolsep][\tabcolsep]
\parbox[t]{0.21\textwidth}{\raggedright \textbf{Variational principle with GHY}} & \parbox[t]{0.34\textwidth}{\raggedright $\delta(S_{\rm EH}+S_{\rm GHY}+S_m)=0$, \newline
$\delta h_{ab}=0$ (fixed induced metric).} & \parbox[t]{0.34\textwidth}{\raggedright ---}\\
\rowcolor[gray]{0.94}[\tabcolsep][\tabcolsep]
\parbox[t]{0.21\textwidth}{\raggedright \textbf{Variational conditions without GHY}} & \parbox[t]{0.34\textwidth}{\raggedright $\delta(\sqrt{|h|}K)=0$, \newline
$\delta h_{ab}=0$} & \parbox[t]{0.34\textwidth}{\raggedright $\delta(\sqrt{|h|}K)=0$, \newline
$\delta h_{ab}\neq0$ allowed (induced metric may vary).}\\
\rowcolor[gray]{1}[\tabcolsep][\tabcolsep]
\parbox[t]{0.21\textwidth}{\raggedright \textbf{Galaxy formation}} & \parbox[t]{0.34\textwidth}{\raggedright Turnaround, collapse and hierarchical assembly of matter within dark matter haloes.} & \parbox[t]{0.34\textwidth}{\raggedright Turnaround, collapse and evolution of the geometry of finite timelike hypersurfaces.}\\
\rowcolor[gray]{0.94}[\tabcolsep][\tabcolsep]
\parbox[t]{0.21\textwidth}{\raggedright \textbf{Statistical description}} & \parbox[t]{0.34\textwidth}{\raggedright Coarse-grained distributions of baryons and dark matter.} & \parbox[t]{0.34\textwidth}{\raggedright Coarse-grained distributions of baryons and canonical hypersurface geometry.}\\
\midrule
\rowcolor[gray]{1}[\tabcolsep][\tabcolsep]
\multicolumn{3}{l}{\normalfont\itshape II. Physical motivation} \\
\rowcolor[gray]{0.94}[\tabcolsep][\tabcolsep]
\parbox[t]{0.21\textwidth}{\raggedright\textbf{Observational motivation}} & \multicolumn{2}{c}{\parbox[t]{0.70\textwidth}{\raggedright Galactic dynamics require additional gravity beyond that sourced by the observed baryons in conventional GR.}}\\
\rowcolor[gray]{1}[\tabcolsep][\tabcolsep]
\parbox[t]{0.21\textwidth}{\raggedright \textbf{Origin of additional gravity}} & \parbox[t]{0.34\textwidth}{\raggedright Gravitational clustering of non-baryonic dark matter.} & \parbox[t]{0.34\textwidth}{\raggedright Statistical geometry of finite timelike hypersurfaces.}\\
\rowcolor[gray]{0.94}[\tabcolsep][\tabcolsep]
\parbox[t]{0.21\textwidth}{\raggedright \textbf{Formation history}} & \parbox[t]{0.34\textwidth}{\raggedright Informs the halo mass, concentration and density profile.} & \parbox[t]{0.34\textwidth}{\raggedright Informs the geometrical scales and homogeneous modes.}\\
\midrule
\rowcolor[gray]{1}[\tabcolsep][\tabcolsep]
\multicolumn{3}{l}{\normalfont\itshape III. Gravitational dynamics} \\
\rowcolor[gray]{0.94}[\tabcolsep][\tabcolsep]
\parbox[t]{0.21\textwidth}{\raggedright\textbf{Canonical geometry}} & \multicolumn{2}{c}{$\Pi_{ab}=K_{ab}-Kh_{ab}$}\\
\rowcolor[gray]{1}[\tabcolsep][\tabcolsep]
\parbox[t]{0.21\textwidth}{\raggedright \textbf{Canonical contribution}} & \parbox[t]{0.34\textwidth}{\raggedright $\Pi_{ab}\delta h^{ab}=0$} & \parbox[t]{0.34\textwidth}{\raggedright $\Pi_{ab}\delta h^{ab}$ retained in the collective variation.}\\
\rowcolor[gray]{0.94}[\tabcolsep][\tabcolsep]
\parbox[t]{0.21\textwidth}{\raggedright \textbf{Effective gravitational source}} & \parbox[t]{0.34\textwidth}{\raggedright Pressureless dark matter at leading order.} & \parbox[t]{0.34\textwidth}{\raggedright Area-to-volume coarse-graining of quasilocal energy and stress, pressureless in the adopted weak-field sector.}\\
\rowcolor[gray]{1}[\tabcolsep][\tabcolsep]
\parbox[t]{0.21\textwidth}{\raggedright \textbf{Effective Einstein equations}} & \parbox[t]{0.34\textwidth}{\raggedright $G_{\mu\nu}=\kappa(T^{\rm bar}_{\mu\nu}+T^{\rm DM}_{\mu\nu})$} & \parbox[t]{0.34\textwidth}{\raggedright $G_{\mu\nu}=\kappa(T^{\rm bar}_{\mu\nu}+T^{\rm geom}_{\mu\nu})$}\\
\rowcolor[gray]{0.94}[\tabcolsep][\tabcolsep]
\parbox[t]{0.21\textwidth}{\raggedright \textbf{Weak-field limit}} & \parbox[t]{0.34\textwidth}{\raggedright $\nabla^2\Phi=4\pi G(\rho_{\rm bar}+\rho_{\rm DM})$} & \parbox[t]{0.34\textwidth}{\raggedright $\nabla^2\Phi=4\pi G(\rho_{\rm bar}+\rho_{\rm geom})$}\\
\midrule
\rowcolor[gray]{1}[\tabcolsep][\tabcolsep]
\multicolumn{3}{l}{\normalfont\itshape IV. Application to the Milky Way} \\
\rowcolor[gray]{0.94}[\tabcolsep][\tabcolsep]
\parbox[t]{0.21\textwidth}{\raggedright \textbf{Circular speed}} & \parbox[t]{0.34\textwidth}{\raggedright $V_c^2=V_{\rm bar}^2+GM_{\rm Ein}(<R)/R$} & \parbox[t]{0.34\textwidth}{\raggedright $V_c^2=V_{\rm bar}^2+\mathcal G(R)/R$ inside $R_{\rm out}$.}\\
\rowcolor[gray]{1}[\tabcolsep][\tabcolsep]
\parbox[t]{0.21\textwidth}{\raggedright \textbf{Galactic parameters}} & \parbox[t]{0.34\textwidth}{\raggedright Halo mass, concentration and Einasto shape: $(M_{200},c_{200},\alpha)$.} & \parbox[t]{0.34\textwidth}{\raggedright Geometrical scale, amplitude, matching radius and mode mixture: $(r_{\rm cg},\eta,R_{\rm out},q)$.}\\
\rowcolor[gray]{0.94}[\tabcolsep][\tabcolsep]
\parbox[t]{0.21\textwidth}{\raggedright \textbf{SHMR}} & \parbox[t]{0.34\textwidth}{\raggedright Relates the stellar mass to the dark matter halo mass.} & \parbox[t]{0.34\textwidth}{\raggedright No independent dark matter halo mass is introduced.}\\
\rowcolor[gray]{1}[\tabcolsep][\tabcolsep]
\parbox[t]{0.21\textwidth}{\raggedright \textbf{Outer rotation curve}} & \parbox[t]{0.34\textwidth}{\raggedright Determined by the radial distribution of baryons and dark matter.} & \parbox[t]{0.34\textwidth}{\raggedright Keplerian exterior from finite-radius Schwarzschild matching.}\\
\bottomrule
\end{tabular}
\caption{Physical assumptions, motivations and gravitational dynamics
in the conventional dark matter description and the non-Dirichlet GR
framework applied to the Milky Way. Entries spanning both model columns
are shared. GHY denotes the Gibbons--Hawking--York term \citet{Padmanabhan2014}. The
non-Dirichlet description includes the statistical area-to-volume
prescription of Section~2.}
\label{tab:dirichlet_comparison}
\end{table*}

\subsection{Admissible normal variations}
\label{app:normal_variations}

To obtain the explicit tensorial form of
Equation~(\ref{eq:mw_normal_variation}), we work
at fixed hypersurface embedding in Gaussian normal
coordinates,
\begin{equation}
 ds^2=d\lambda^2+h_{ab}(\lambda,y)dy^ady^b.
 \label{eq:mw_gaussian}
\end{equation}
For variations preserving this coordinate gauge,
$\delta h^{ab}=-h^{ac}h^{bd}\delta h_{cd}$ and
$\chi=\frac12h^{ab}\delta h_{ab}$.
Using $K=\frac12h^{ab}\partial_\lambda h_{ab}$,
we obtain
\begin{align}
 \delta K
 &=\frac12\delta h^{ab}\partial_\lambda h_{ab}
 +\frac12h^{ab}\partial_\lambda\delta h_{ab}
 \nonumber\\
 &=\frac12h^{ab}\partial_\lambda\delta h_{ab}
 -K^{ab}\delta h_{ab}
 =\partial_\lambda\chi.
 \label{eq:mw_deltaK}
\end{align}
Substituting into Equation~(\ref{eq:mw_normal_variation})
gives
\begin{equation}
 \frac12h^{ab}\partial_\lambda\delta h_{ab}
 =
 \left(K^{ab}-\frac12Kh^{ab}\right)\delta h_{ab}
 \label{eq:mw_normal_trace}
\end{equation}
on each selected timelike hypersurface $\Sigma_\alpha$.
This scalar constraint fixes the trace of the normal
derivative of $\delta h_{ab}$, leaving its trace-free
part unconstrained by the non-Dirichlet condition itself.

\subsection{Canonical geometry and area-to-volume conversion}

For the stationary weak-field metric
(\ref{eq:mw_weakmetric}), the timelike and angular
projections of the extrinsic curvature satisfy
\begin{equation}
 K_\parallel=-\Phi',
 \qquad
 K_\perp=\frac{1+\Psi}{R}-\Psi',
\end{equation}
where $K_\parallel=K_{ab}u^au^b$ and
$K_\perp=\frac12q^{ab}K_{ab}$.
The isometrically matched Minkowski reference has
\begin{equation}
 K_\parallel^{\rm ref}=0,
 \qquad
 K_\perp^{\rm ref}=\frac{1}{R(1-\Psi)},
\end{equation}
since the areal radius is $R(1-\Psi)$ at this order.
The reference-subtracted curvature projections are
therefore
\begin{equation}
 \Delta K_\parallel=-\Phi',
 \qquad
 \Delta K_\perp=-\Psi'.
\end{equation}
Using $h_{ab}=-u_au_b+q_{ab}$ and
$K=-K_\parallel+2K_\perp$, the reference-subtracted
canonical momentum becomes
\begin{equation}
 P_{ab}
 =2\Delta K_\perp u_au_b
 +(\Delta K_\parallel-\Delta K_\perp)q_{ab}.
 \label{eq:mw_canonical_decomp}
\end{equation}
The corresponding energy density and tangential stress
of $\tau^{\rm ren}_{ab}=-P_{ab}/\kappa$ give
Equation~(\ref{eq:mw_byprojections}).

To construct the macroscopic gravitational source,
we denote the spatial cuts of the timelike hypersurfaces
by $S_\alpha(t_X)$, evaluated on the spatial slice
through $X$. The surface tensors are projected and
parallel-transported from $Y\in S_\alpha(t_X)$ to
the common tangent space at $X$, giving
$\widetilde P_{\mu\nu}(X\leftarrow Y)$.
The covariant area-to-volume map is
\begin{equation}
 \begin{split}
 \mathscr C_\ell[P]_{\mu\nu}(X)
 ={}&\int d\mu(\alpha;X)
 \int_{S_\alpha(t_X)}dA_Y\times W_\ell(X,Y)
 \widetilde P_{\mu\nu}(X\leftarrow Y).
 \end{split}
 \label{eq:covmap}
\end{equation}
Here $d\mu(\alpha;X)$ weights the statistical family of
hypersurfaces, while $W_\ell(X,Y)$ determines the
spatial weighting of the surface elements.
With the volume normalization
$\int dV_\gamma\,W_\ell(X,Y)=1$,
the kernel has dimensions $L^{-3}$.
Consequently, the surface integral supplies an
area-to-volume factor with dimensions $L^{-1}$.

The effective geometrical tensor
$T^{(\rm geom)}_{\mu\nu}
=-\mathscr C_\ell[P]_{\mu\nu}/\kappa$
thus represents the conversion of quasilocal energy
and stress into four-dimensional energy and stress
densities. In the stationary spherical reduction,
this conversion is specified by the radial averaging
prescription (\ref{eq:mw_areaaverage}) and the length
$r_{\rm cg}$.

For an ensemble prescription admitting the functional
variation (\ref{eq:mw_effective_variation}), a necessary
local integrability condition is
\begin{equation}
 \frac{\delta[\sqrt{-g(x)}T^{(\rm geom)}_{\mu\nu}(x)]}
 {\delta g^{\rho\sigma}(y)}
 =
 \frac{\delta[\sqrt{-g(y)}T^{(\rm geom)}_{\rho\sigma}(y)]}
 {\delta g^{\mu\nu}(x)}.
 \label{eq:mw_integrability}
\end{equation}
The functional derivatives include the metric dependence
of the ensemble measure, spatial kernel and tensor
transport. Diffeomorphism invariance of the effective
functional, with the ensemble variables on shell,
then yields
$\nabla^\mu T^{(\rm geom)}_{\mu\nu}=0$
\citep{KumarEnziBacon2026,KumarCMB2026}.
The pressureless geometrical tensor derived in
Section~\ref{sec:gr} describes the leading stationary
weak-field sector of this construction. 

Furthermore, in the stationary weak-field limit,
$T^{(\rm geom)\,\mu}{}_\nu
=\operatorname{diag}(-\rho_{\rm geom},0,0,0)$,
with $\partial_t\rho_{\rm geom}=0$.
Since $\rho_{\rm geom}$ and the metric potentials
$\Phi,\Psi$ are of first order in the weak-field
expansion parameter $\epsilon$, we obtain
\begin{equation}
 \nabla_\mu T^{(\rm geom)\,\mu}{}_\nu
 =\mathcal O(\epsilon^2).
\end{equation}
The geometrical energy--momentum tensor is therefore
conserved to the perturbative order considered here.

\section{Radial Green function and exterior matching}\label{app:radial}
The homogeneous basis of Equation~(\ref{eq:gr}) consists of $h_1(R)=xI_1(x)$ and $h_2(R)=xK_1(x)$, with $x=2\sqrt{R/r_{\rm cg}}$. Using the observed baryonic circular-speed profile, we obtain the particular integral
\begin{align}
\mathcal P(R)=\frac12\bigg[h_1(R)\int_{R_{\min}}^R ds\,h_2(s)V_{\rm bar}^2(s)
-h_2(R)\int_{R_{\min}}^R ds\,h_1(s)V_{\rm bar}^2(s)\bigg],
\label{eq:particular}
\end{align}
where $R_{\min}=0.02\,{\rm kpc}$. We normalize the homogeneous amplitude using $M_{\rm bar}=\sum_j f_j M_j$ in Equation~(\ref{eq:grsol}) and match the circular speed continuously at $R_{\rm out}$. The exterior then has $V_{\rm GR}^2\propto R^{-1}$ and an associated constant effective gravitating mass $M_{\rm eff}=R_{\rm out}V_{\rm GR}^2(R_{\rm out})/G$.

\section{Priors and covariance diagnostics}
\label{app:stat}

We assign uniform priors to
$\log_{10}(r_{\rm cg}/{\rm kpc})$ over
$[\log_{10}2.731,\log_{10}273.1]$,
to $\log_{10}\eta$ over $[-1,1]$,
to $R_{\rm out}/{\rm kpc}$ over $[12,25]$,
and to $q$ over $[-1,0]$.
The logarithmic prior on $r_{\rm cg}$ spans two
decades in the radial scale of the geometrical
response. The range $q\in[-1,0]$ encompasses the
spherical turnaround estimate while accommodating
variations associated with the assembly history
of the Milky Way. As described in
Section~\ref{sec:gr}, the amplitude $\eta$
measures the homogeneous geometrical contribution
to the effective gravitating mass at $R_{\rm out}$
relative to the baryonic mass. Its logarithmic
prior allows a variation by one order of magnitude
on either side of unity.

The matching-radius prior is motivated by the
outer decline of the Galactic rotation curve
reported in stellar kinematic studies
\citep{Wang2023,Jiao2023,Ou2024,Jiao2026}.
The joint ND-GR prior is restricted to the physically
admissible configurations satisfying
Eq.~(\ref{eq:physical_admissibility}).
These conditions introduce correlations between the
gravitational parameters, despite their initially
independent prior distributions.
In our JAXNS implementation, we exclude configurations
violating these conditions and evaluate the Bayesian
evidence with respect to the prior normalized over
the physically admissible domain.

In both Einasto analyses, we sample
$\log_{10}c_{200}$ uniformly over
$[\log_{10}2,\log_{10}40]$ and $\alpha$ uniformly
over $[0.01,2]$. The broad halo-mass prior is
uniform in $m=\log_{10}(M_{200}/M_\odot)$
over $[10,13]$, while the SHMR comparison uses
the normalized conditional prior
(\ref{eq:shmr}) over the same interval.
For the GP covariance parameters, we adopt
independent logarithmically uniform priors with $A_{\rm Ou}\in[0.1,15]$ and
$A_{\rm Sofue}\in[0.1,12]$ in ${\rm km\,s^{-1}}$,
and $\ell_{\rm Ou}\in[10^{-0.5},6]$ and
$\ell_{\rm Sofue}\in[0.15,2]$ in ${\rm kpc}$.
Together with the three baryonic scale factors,
this gives 11 sampled parameters for ND-GR
and 10 for each Einasto model.
At each posterior draw we calculate the
GP quadratic form
$\chi^2_{\rm GP}
=\boldsymbol\Delta^{\mathsf T}
K^{-1}\boldsymbol\Delta$,
using the covariance associated with
that realization.
We evaluate the full quadratic form
and its individual survey contributions,
and compute their averages over 4000
posterior draws for each model.
The statistics reported in
Figures~\ref{fig:curves}
and~\ref{fig:ouonly} are normalized by
the corresponding number of measurements.
For the external Jiao comparisons,
we evaluate Equation~(\ref{eq:external_chi2})
using the posterior-mean circular-speed
profiles and the published individual
uncertainties.
For the separate Ou-only analysis, we fit the fixed B2 baryonic model with diagonal velocity errors and count $\nu=37-k$ degrees of freedom. Using residual-sign-dependent asymmetric errors gives $\chi^2_\nu=1.906$ for GR and $2.893$ for Einasto, compared with the symmetrized-error values quoted in the main text.

\bibliographystyle{aasjournal}
\bibliography{references}
\end{document}